\documentclass[conference,draftclsnofoot,onecolumn]{IEEEtran}

\usepackage{cite}
\usepackage{amsmath,amssymb,amsfonts}

\allowdisplaybreaks

\usepackage{mleftright}       
\mleftright                   

\usepackage{graphicx}
\usepackage{textcomp}

\newcommand{\Z}{\ensuremath\mathbb{Z}}

\let\phi\varphi

\newtheorem{theorem}{Theorem}
\newtheorem{lemma}{Lemma}
\newtheorem{proposition}{Proposition}

\usepackage{hyperref} 

\begin{document}

\title{A Disproof of the Jog-Anantharam Conjecture on Mrs. Gerber's Lemma 
}

\author{%
%
\IEEEauthorblockN{Antoine Roullet and Olivier Rioul}
\IEEEauthorblockA{\textit{LTCI, Télécom Paris, Institut Polytechnique de Paris, France} \\
\{firstname.lastname\}@telecom-paris.fr
}
}

\maketitle

\begin{abstract}
Mrs. Gerber's lemma was originally proved for independent binary random variables. Jog and Anantharam extended it to binary Abelian groups whose order is a power of two, and conjectured that the result holds for every finite Abelian group. We prove that the conjecture already fails for the ternary cyclic group, the simplest unsettled case.
\end{abstract}


\section{Introduction}

Let $G$ be a finite Abelian group $G$ of order $M$ (noted additively). Let $f_{G}(x, y)$ be the minimum Shannon entropy $H(X + Y)$ over all independent $G$-valued random variables $X$ and $Y$ with individual entropies $H(X) = x$ and $H(Y) = y$. 
\emph{Mrs. Gerber's lemma} (MGL) refers to the statement that $x \mapsto f_{G}(x, y)$ is convex in one variable ($x$ or $y$) when the other variable is fixed. 
Wyner and Ziv~\cite{b1} originally proved it in 1973 for $G=\Z_2$, and extended it to $\mathbb{Z}_{2}^{n}$ by induction on $n$ via the chain rule of entropy. 
A simple proof is given in the recent survey~\cite{b3} using the discrete Fourier transform (DFT) and a ``pivotal lemma,''~\cite[\S~4.2]{b3} which also covers some generalizations to the Rényi entropy. 

In 2014, Jog and Anantharam~\cite{b2} settled the case of any finite abelian group $G$ of order $2^{n}$. Unlike $\mathbb{Z}_{2}^{n}$, an arbitrary abelian $2$-group such as $\Z_{2^n}$ need not split as a direct product of copies of $\mathbb{Z}_{2}$, yet any group of order $2^{n}$ contains a subgroup $H$ isomorphic to $\mathbb{Z}_{2}$ whose quotient $G/H$ has order $2^{n-1}$, which enables an induction by conditioning on cosets.

In their paper,  Jog and Anantharam~\cite{b2} conjectured that the result holds to arbitrary finite Abelian groups.
A general approach to test the conjecture beyond $2$-groups would be to use Kronecker's decomposition theorem and the Chinese remainder theorem, which show that every finite abelian group is isomorphic to a direct product of primary cyclic groups $\mathbb{Z}_{p^{n}}$ ($p$ prime). Since all groups of order $2^{n}$ are already covered, the first open cases are cyclic groups $\mathbb{Z}_{p^{n}}$ for odd primes $p$, and in particular cyclic groups of prime order $\mathbb{Z}_{p}$. 

In this paper, based on the approach in~\cite{b3} (use of DFT and pivotal lemma), we show that the conjecture fails as soon as $p = 3$, i.e., on $G = \mathbb{Z}_{3}$.

\section{The Binary Case Revisited via Discrete Fourier Analysis}

We first revisit the classical binary case $p = 2$, i.e., $G = \mathbb{Z}_{2} = \{0, 1\}$. Following~\cite{b3}, we reformulate the problem in the discrete Fourier transform (DFT) domain and prove the binary MGL using sensitivity, discrete Fisher information, and elasticity.

\subsection{Statement of the Binary MGL and DFT Reformulation}

Let $h_{2}(u) = -u\ln u - (1 - u)\ln(1 - u)$ for $u \in [0, 1]$ denote the binary Shannon entropy in nats, and let $h_{2}^{-1} : [0, \ln 2] \to [0, 1/2]$ be its inverse on $[0, 1/2]$. For $x, y \in [0, \ln 2]$, define
\begin{equation}
f_{2}(x, y) \triangleq  h_{2}\big(h_{2}^{-1}(x) * h_{2}^{-1}(y)\big),\label{eq:f2_classical}
\end{equation}
where $u * v \triangleq  u(1 - v) + (1 - u)v$ for $u, v \in [0, 1/2]$.

\begin{theorem}[Binary MGL~\cite{b2}]\label{thm:binary_mgl}
For every fixed $y \in [0, \ln 2]$, the function $x \mapsto f_{2}(x, y)$ is convex on $[0, \ln 2]$.
\end{theorem}

As shown in~\cite{b3},~\eqref{eq:f2_classical} simplifies in the DFT domain on $\mathbb{Z}_{2}$. Any probability distribution $P = (p_{0}, p_{1})$ on $\mathbb{Z}_{2}$ has DFT coefficients $\hat{P}(0) = 1$ and $\theta \triangleq  \hat{P}(1) = p_{0} - p_{1} \in [-1, 1]$, so that
\begin{equation}
P_{\theta} = \left(\frac{1 + \theta}{2},\, \frac{1 - \theta}{2}\right).\label{eq:P_theta_z2}
\end{equation}
By translation invariance of Shannon entropy on $\mathbb{Z}_{2}$, we may restrict attention to $\theta, \eta \in [0, 1]$. For independent random variables $X \sim P_{\theta}$ and $Y \sim P_{\eta}$, the DFT convolution property yields $\widehat{P_{\theta} * P_{\eta}}(1) = \hat{P}_{\theta}(1)\hat{P}_{\eta}(1) = \theta\eta$, and hence
\begin{equation}
P_{\theta} * P_{\eta} = P_{\theta\eta}.\label{eq:conv_dft_z2}
\end{equation}
For $\theta \in [0, 1]$, define $\varphi_{2}(\theta) \triangleq  H(P_{\theta})$,
\begin{equation}
\varphi_{2}(\theta) = \ln 2 - \frac{1}{2}\Big((1 + \theta)\ln(1 + \theta) + (1 - \theta)\ln(1 - \theta)\Big).\label{eq:phi2_z2}
\end{equation}
The map $\varphi_{2} : [0, 1] \to [0, \ln 2]$ is continuous and strictly decreasing, with inverse $\varphi_{2}^{-1}(x) = 1 - 2h_{2}^{-1}(x)$. Consequently,~\eqref{eq:f2_classical} can be rewritten as
\begin{equation}
f_{2}(x, y) = \varphi_{2}\big(\varphi_{2}^{-1}(x)\varphi_{2}^{-1}(y)\big).\label{eq:f2_phi2_z2}
\end{equation}

\subsection{Pivotal Lemma and a Simple Proof of Theorem~\ref{thm:binary_mgl}}

More generally, let $\varphi : [0, 1] \to [0, h_{\max}]$ be continuous, strictly decreasing, and twice continuously differentiable on $(0, 1)$ with $\varphi' < 0$. For $\theta \in (0, 1)$, we define:
\begin{itemize}
\item the \emph{sensitivity} $S(\theta) \triangleq  -\varphi'(\theta) > 0$;
\item the \emph{discrete Fisher information} $I(\theta) \triangleq  -\varphi''(\theta) = S'(\theta)$, which coincides with the discrete Fisher information of $P_{\theta}$;
\item the \emph{elasticity of sensitivity}~\cite{b4}
\begin{equation}
\mathcal{E}_{S}(\theta) \triangleq  \frac{\theta S'(\theta)}{S(\theta)} = \frac{\theta I(\theta)}{S(\theta)}.\label{eq:elasticity_def}
\end{equation}
\end{itemize}
Here, $\mathcal{E}_{S}(\theta)$ adapts the classical \emph{elasticity operator} introduced in economics by Marshall~\cite{b4}.

\begin{lemma}[Pivotal Lemma~\cite{b3}]\label{lem:pivotal}
Let $\varphi : [0, 1] \to [0, h_{\max}]$ be continuous, strictly decreasing, and twice continuously differentiable on $(0, 1)$ with $\varphi' < 0$. For every $\eta \in (0, 1)$, the function $x \mapsto \varphi\big(\eta\varphi^{-1}(x)\big)$ is convex (respectively, strictly convex) on $[0, h_{\max}]$ if and only if the elasticity $\mathcal{E}_{S}(\theta)$ is nondecreasing (respectively, strictly increasing) on $(0, 1)$.
\end{lemma}
For completeness we give a proof adapted to the framework of this paper.

\begin{IEEEproof}
Set $\theta = \varphi^{-1}(x) \in (0, 1)$. Since $dx/d\theta = \varphi'(\theta) = -S(\theta) < 0$, the chain rule yields
\begin{equation}
\frac{d}{dx}\varphi\big(\eta\varphi^{-1}(x)\big) = \frac{\eta\,\varphi'(\eta\theta)}{\varphi'(\theta)} = \frac{\eta\,S(\eta\theta)}{S(\theta)}.\label{eq:pivotal_first_deriv}
\end{equation}
Since $\theta = \varphi^{-1}(x)$ is strictly decreasing in $x$, $x \mapsto \varphi\big(\eta\varphi^{-1}(x)\big)$ is convex (respectively, strictly convex) on $(0, h_{\max})$ if and only if $\theta \mapsto \eta S(\eta\theta)/S(\theta)$ is nonincreasing (respectively, strictly decreasing) on $(0, 1)$. Taking the logarithmic derivative with respect to $\theta$ gives
\begin{equation}
\frac{d}{d\theta}\ln\!\left(\frac{\eta\,S(\eta\theta)}{S(\theta)}\right) = \frac{\eta\,S'(\eta\theta)}{S(\eta\theta)} - \frac{S'(\theta)}{S(\theta)} = \frac{\mathcal{E}_{S}(\eta\theta) - \mathcal{E}_{S}(\theta)}{\theta},\label{eq:pivotal_log_deriv}
\end{equation}
which is nonpositive (respectively, negative) for all $\theta, \eta \in (0, 1)$ if and only if $\mathcal{E}_{S}(\eta\theta) \le \mathcal{E}_{S}(\theta)$ for all $\theta, \eta \in (0, 1)$, i.e., $\mathcal{E}_{S}$ is nondecreasing (respectively, strictly increasing) on $(0, 1)$. By continuity, convexity extends to $[0, h_{\max}]$.
\end{IEEEproof}

\begin{IEEEproof}[A Simple Proof of Theorem~\ref{thm:binary_mgl}]
For $y = 0$ and $y = \ln 2$, we have $f_{2}(x, 0) = x$ and $f_{2}(x, \ln 2) = \ln 2$, both of which are affine and therefore convex on $[0, \ln 2]$. We may now assume that $y \in (0, \ln 2)$.
From Lemma~\ref{lem:pivotal}, Theorem~\ref{thm:binary_mgl} is now equivalent to the statement that $\mathcal{E}_{S_{2}}$ is strictly increasing on $(0, 1)$.

Differentiating~\eqref{eq:phi2_z2} twice on $(0, 1)$ gives $S_{2}(\theta) = \operatorname{artanh}\theta$ and $I_{2}(\theta) = 1/(1 - \theta^{2})$, so that
\begin{equation}
\mathcal{E}_{S_{2}}(\theta) = \frac{\theta}{(1 - \theta^{2})\operatorname{artanh}\theta}
\end{equation}
Making the change of variable $\theta=\tanh t$, this reads 
\begin{equation}
 \frac{\tanh t}{(1 - \tanh^{2} t)t} =  \frac{\tanh t}{(1 - \tanh^{2} t)t}=\frac{\cosh t \sinh t }t=\frac{\sinh (2t)}{2t}
\end{equation} 
which is strictly increasing in $t>0$ (hence in $\theta\in(0, 1)$) since $\frac{\mathrm{d}}{\mathrm{d} t}({\sinh t}/{t})=({\cosh t}/{t})(1-{\tanh t}/{t})>0$.

\end{IEEEproof}

\section{Transition to $\mathbb{Z}_{3}$: Local Analysis Near Uniformity}\label{sec:Z3_local}

On the binary group $\mathbb{Z}_{2}$, Shannon entropy uniquely determines a distribution up to a permutation of its coordinates. On $\mathbb{Z}_{3} = \{0, 1, 2\}$, by contrast, fixing the entropy leaves infinitely many distributions, which trace one-dimensional iso-entropy curves in the probability simplex $\mathcal{P}(\mathbb{Z}_{3})$. For independent $\mathbb{Z}_{3}$-valued random variables $X$ and $Y$ with distributions $P_{X}, P_{Y} \in \mathcal{P}(\mathbb{Z}_{3})$, the minimum output entropy function is defined for $x, y \in [0, \ln 3]$ by
\begin{equation}
f_{3}(x, y) \triangleq  \min_{\substack{P_{X}, P_{Y} \in \mathcal{P}(\mathbb{Z}_{3}) \\ H(X) = x,\, H(Y) = y}} H(X + Y),\label{eq:f3_def}
\end{equation}
where $+$ denotes addition modulo~$3$. We analyze the minimizers in~\eqref{eq:f3_def} in the high-entropy regime, near the uniform distribution $U \triangleq  (1/3, 1/3, 1/3)$.

\subsection{Perturbative Formulation, Convolution, and Redundancy}

In a neighborhood of $U$, the distributions $P_{X}$ and $P_{Y}$ can be written as additive perturbations $P_{X} = U + \varepsilon$ and $P_{Y} = U + \delta$, i.e.,
\begin{equation}
P_{X}(j) = \frac{1}{3} + \varepsilon_{j}, \qquad P_{Y}(j) = \frac{1}{3} + \delta_{j}, \qquad j \in \{0, 1, 2\},\label{eq:perturb_Z3}
\end{equation}
where the perturbation vectors $\varepsilon = (\varepsilon_{0}, \varepsilon_{1}, \varepsilon_{2})$ and $\delta = (\delta_{0}, \delta_{1}, \delta_{2})$ satisfy the zero-sum constraints $\sum_{j=0}^{2} \varepsilon_{j} = \sum_{j=0}^{2} \delta_{j} = 0$ and have small sup-norms $\|\varepsilon\|_{\infty}, \|\delta\|_{\infty} \ll 1$.

The distribution $P_{X+Y}$ of the sum $X + Y \bmod 3$ is given by the circular convolution $P_{X} * P_{Y}$. By bilinearity of convolution, together with $U * U = U$ and $U * \delta = \varepsilon * U = 0$, we directly obtain
\begin{equation}
P_{X+Y} = (U + \varepsilon) * (U + \delta) = U + (\varepsilon * \delta).\label{eq:conv_perturb_Z3}
\end{equation}

Recall that the Shannon entropy $H(X) = -\sum_{j=0}^{2} P_{X}(j)\ln P_{X}(j)$ (in nats, with $0\ln 0 \triangleq  0$) attains its unique maximum $\ln 3$ at $U$. A convenient measure of distance to uniformity is the \emph{redundancy} (or entropy deficit). For target marginal entropies $x = H(X)$ and $y = H(Y)$, we define
\begin{equation}
\Delta x \triangleq  \ln 3 - x \ge 0, \qquad \Delta y \triangleq  \ln 3 - y \ge 0,\label{eq:redundancy_Z3}
\end{equation}
and denote the output redundancy by $\Delta_{X+Y} \triangleq  \ln 3 - H(X + Y)$. Minimizing $H(X + Y)$ in~\eqref{eq:f3_def} is therefore equivalent to maximizing $\Delta_{X+Y}$ subject to the fixed marginal redundancies $\Delta x$ and $\Delta y$.

\subsection{DFT Representation and Cosine-Wave Form of Perturbations}

We next evaluate the circular convolution $\varepsilon * \delta$ in the discrete Fourier transform (DFT) domain on $\mathbb{Z}_{3}$. For any vector $v = (v_{0}, v_{1}, v_{2})$, its DFT coefficients are defined by
\begin{equation}
\hat{v}(k) \triangleq  \sum_{j=0}^{2} v_{j}\omega^{-jk}, \qquad k \in \{0, 1, 2\},\label{eq:dft_Z3_def}
\end{equation}
where $\omega \triangleq e^{i 2\pi / 3}$. Since $\sum_{j=0}^{2} \varepsilon_{j} = \sum_{j=0}^{2} \delta_{j} = 0$, the zero-frequency components vanish: $\hat{\varepsilon}(0) = \hat{\delta}(0) = 0$.

\begin{lemma}[Cosine Parameterization of Perturbations]\label{lem:eps_quad}
Every nonzero real perturbation $\varepsilon = (\varepsilon_{0}, \varepsilon_{1}, \varepsilon_{2})$ on $\mathbb{Z}_{3}$ satisfying $\hat{\varepsilon}(0) = 0$ is uniquely written as
\begin{equation}
\varepsilon_{j} = A_{x}\cos\!\left(\frac{2\pi j}{3} + \theta_{x}\right), \qquad j \in \{0, 1, 2\},\label{eq:eps_cosine}
\end{equation}
with $A_{x} > 0$ and $\theta_{x} \in [0, 2\pi)$.
\end{lemma}

\begin{IEEEproof}
Since $\varepsilon$ is real-valued, Hermitian symmetry gives $\hat{\varepsilon}(2) = \overline{\hat{\varepsilon}(1)}$. Moreover, $\hat{\varepsilon}(0) = 0$ and $\varepsilon \neq 0$ imply $\hat{\varepsilon}(1) \neq 0$, which we write in polar form as $\hat{\varepsilon}(1) = \rho_{x}e^{i\theta_{x}}$ with $\rho_{x} > 0$ and $\theta_{x} \in [0, 2\pi)$. By Fourier inversion, for every $j \in \{0, 1, 2\}$,
\begin{align}
\varepsilon_{j}
&= \frac{1}{3}\sum_{k=0}^{2} \hat{\varepsilon}(k)\omega^{jk} = \frac{1}{3}\Big(\hat{\varepsilon}(1)\omega^{j} + \overline{\hat{\varepsilon}(1)}\omega^{-j}\Big)\nonumber\\
&= \frac{2}{3}\operatorname{Re}\!\left(\rho_{x}e^{i\theta_{x}}e^{i 2\pi j / 3}\right) = \frac{2\rho_{x}}{3}\cos\!\left(\frac{2\pi j}{3} + \theta_{x}\right).\label{eq:eps_inv_dft}
\end{align}
Setting $A_{x} \triangleq  2\rho_{x}/3 > 0$ gives~\eqref{eq:eps_cosine}, and uniqueness follows from the bijectivity of the DFT.
\end{IEEEproof}

Applying Lemma~\ref{lem:eps_quad} to both marginal perturbations near uniformity gives the first structural form of candidate minimizers in~\eqref{eq:f3_def}:
\begin{equation}
P_{X}(j) = \frac{1}{3} + A_{x}\cos\!\left(\frac{2\pi j}{3} + \theta_{x}\right), \quad P_{Y}(j) = \frac{1}{3} + A_{y}\cos\!\left(\frac{2\pi j}{3} + \theta_{y}\right),\label{eq:PX_PY_cosine}
\end{equation}
parameterized by amplitudes $A_{x}, A_{y} > 0$ and phases $\theta_{x}, \theta_{y} \in [0, 2\pi)$.

\subsection{Third-Order Redundancy Expansion and Phase Quantization}

Expanding the Shannon entropy around $U$ up to third order determines the optimal phases $\theta_{x}$ and $\theta_{y}$ in~\eqref{eq:PX_PY_cosine}.

\begin{lemma}[Third-Order Entropy Expansion on $\mathbb{Z}_{3}$]\label{lm:ordre3}
For $P_{X}(j) = \frac{1}{3} + A_{x}\cos\!\left(\frac{2\pi j}{3} + \theta_{x}\right)$ on $\mathbb{Z}_{3}$, as $A_{x} \to 0^{+}$,
\begin{equation}
H(X) = \ln 3 - \frac{9}{4}A_{x}^{2} + \frac{9}{8}A_{x}^{3}\cos(3\theta_{x}) + O(A_{x}^{4}),\label{eq:H_order3}
\end{equation}
where the remainder $O(A_{x}^{4})$ holds uniformly in $\theta_{x} \in [0, 2\pi)$.
\end{lemma}

\begin{IEEEproof}
Let $\ell(t) \triangleq  -t\ln t$ for $t > 0$, whose derivatives at $t_{0} = 1/3$ are $\ell'(1/3) = \ln 3 - 1$, $\ell''(1/3) = -3$, and $\ell'''(1/3) = 9$, with $\ell^{(4)}(t) = -2/t^{3}$. Expanding $\ell(1/3 + \varepsilon_{j})$ to third order with the Lagrange remainder gives
\begin{equation}
\ell\!\left(\frac{1}{3} + \varepsilon_{j}\right) = \frac{\ln 3}{3} + (\ln 3 - 1)\varepsilon_{j} - \frac{3}{2}\varepsilon_{j}^{2} + \frac{3}{2}\varepsilon_{j}^{3} + R_{4}(\varepsilon_{j}),\label{eq:taylor_ell_3}
\end{equation}
where $R_{4}(\varepsilon_{j}) = \frac{1}{24}\ell^{(4)}(1/3 + \xi_{j})\varepsilon_{j}^{4}$ with $\xi_{j}$ between $0$ and $\varepsilon_{j}$. For sufficiently small $A_{x}$, $1/3 + \xi_{j}$ remains in a compact subset of $(0, 1)$, so $|\ell^{(4)}(1/3 + \xi_{j})| \le K$ for a constant $K > 0$ independent of $\theta_{x}$. Summing over $j \in \{0, 1, 2\}$ and using $|\cos(\cdot)| \le 1$ yields
\begin{equation}
\left|\sum_{j=0}^{2} R_{4}(\varepsilon_{j})\right| \le \frac{K}{24}A_{x}^{4}\sum_{j=0}^{2} \cos^{4}\!\left(\frac{2\pi j}{3} + \theta_{x}\right) \le \frac{K}{8}A_{x}^{4},\label{eq:R4_uniform}
\end{equation}
so the remainder is $O(A_{x}^{4})$ uniformly in $\theta_{x}$.

For the trigonometric sums with $\phi_{j} \triangleq  \frac{2\pi j}{3} + \theta_{x}$, we have $\sum_{j=0}^{2} \cos\phi_{j} = 0$, while $\cos^{2}\phi_{j} = \frac{1}{2} + \frac{1}{2}\cos(2\phi_{j})$ and $\cos^{3}\phi_{j} = \frac{3}{4}\cos\phi_{j} + \frac{1}{4}\cos(3\phi_{j})$ yield
\begin{equation}
\sum_{j=0}^{2} \cos^{2}\phi_{j} = \frac{3}{2}, \qquad \sum_{j=0}^{2} \cos^{3}\phi_{j} = \frac{3}{4}\cos(3\theta_{x}),\label{eq:cos_sums}
\end{equation}
since $\sum_{j=0}^{2} \cos(2\phi_{j}) = 0$ and $\cos(3\phi_{j}) = \cos(3\theta_{x})$ for all $j \in \{0, 1, 2\}$. Summing~\eqref{eq:taylor_ell_3} over $j \in \{0, 1, 2\}$ and substituting~\eqref{eq:R4_uniform} and~\eqref{eq:cos_sums} gives~\eqref{eq:H_order3}.
\end{IEEEproof}

By Lemma~\ref{lm:ordre3}, the marginal redundancy constraint $\Delta x = \ln 3 - H(X)$ reads
\begin{equation}
\Delta x = \frac{9}{4}A_{x}^{2} - \frac{9}{8}A_{x}^{3}\cos(3\theta_{x}) + O(A_{x}^{4}).\label{eq:contrainte_cubique}
\end{equation}
At second order, $\Delta x = \frac{9}{4}A_{x}^{2} + O(A_{x}^{3})$, which gives $A_{x} = \frac{2}{3}\sqrt{\Delta x} + O(\Delta x)$. Substituting this relation into~\eqref{eq:contrainte_cubique} expresses $A_{x}^{2}$ in terms of $\Delta x$ and $\theta_{x}$:
\begin{equation}
A_{x}^{2} = \frac{4}{9}\Delta x + \frac{4}{27}\Delta x^{3/2}\cos(3\theta_{x}) + O(\Delta x^{2}),\label{eq:A2_phase_z3}
\end{equation}
and analogously for $P_{Y}$,
\begin{equation}
A_{y}^{2} = \frac{4}{9}\Delta y + \frac{4}{27}\Delta y^{3/2}\cos(3\theta_{y}) + O(\Delta y^{2}).\label{eq:B2_phase_z3}
\end{equation}
Note that the phases $\theta_{x}$ and $\theta_{y}$ do not appear at second order ($A_{x}^{2} = \frac{4}{9}\Delta x + O(\Delta x^{3/2})$), they enter only at third order.

We next evaluate the circular convolution of two cosine sequences on $\mathbb{Z}_{3}$.

\begin{lemma}[Circular Convolution of Perturbations on $\mathbb{Z}_{3}$]\label{lem:conv_eps_delta}
For $\varepsilon_{j} = A_{x}\cos\!\left(\frac{2\pi j}{3} + \theta_{x}\right)$ and $\delta_{j} = A_{y}\cos\!\left(\frac{2\pi j}{3} + \theta_{y}\right)$ with $\hat{\varepsilon}(1) = \rho_{x}e^{i\theta_{x}}$ and $\hat{\delta}(1) = \rho_{y}e^{i\theta_{y}}$, their circular convolution $\zeta \triangleq  \varepsilon * \delta$ is given by
\begin{equation}
\zeta_{j} = \frac{2}{3}\rho_{x}\rho_{y}\cos\!\left(\frac{2\pi j}{3} + \theta_{x} + \theta_{y}\right) = \frac{3}{2}A_{x}A_{y}\cos\!\left(\frac{2\pi j}{3} + \theta_{x} + \theta_{y}\right).\label{eq:conv_eps_delta}
\end{equation}
\end{lemma}

\begin{IEEEproof}
Since $\varepsilon$ and $\delta$ are real zero-sum vectors on $\mathbb{Z}_{3}$, so is $\zeta = \varepsilon * \delta$. By the DFT convolution theorem, $\widehat{(\varepsilon * \delta)}(1) = \hat{\varepsilon}(1)\hat{\delta}(1) = \rho_{x}\rho_{y}e^{i(\theta_{x} + \theta_{y})}$, and applying Lemma~\ref{lem:eps_quad} (with $A_{x} = \frac{2}{3}\rho_{x}$ and $A_{y} = \frac{2}{3}\rho_{y}$) yields~\eqref{eq:conv_eps_delta}.
\end{IEEEproof}

\begin{theorem}[Phase Quantization of Minimizers]\label{thm:phase}
There exists $\varepsilon_{0} > 0$ such that for all $x, y \in (\ln 3 - \varepsilon_{0}, \ln 3)$, any pair of independent distributions $(P_{X}, P_{Y})$ achieving the minimum in~\eqref{eq:f3_def} satisfies
\begin{equation}
\theta_{x} \equiv 0 \pmod{\frac{2\pi}{3}} \quad \text{and} \quad \theta_{y} \equiv 0 \pmod{\frac{2\pi}{3}}.\label{eq:phase_quant}
\end{equation}
\end{theorem}

\begin{IEEEproof}
Minimizing $H(X + Y)$ is equivalent to maximizing $\Delta_{X+Y} = \ln 3 - H(X + Y)$. Applying Lemma~\ref{lm:ordre3} to $P_{X+Y} = U + \zeta$ with $C = \frac{3}{2}A_{x}A_{y}$ yields
\begin{align}
\Delta_{X+Y}
&= \frac{9}{4}C^{2} - \frac{9}{8}C^{3}\cos\big(3(\theta_{x} + \theta_{y})\big) + O(C^{4})\nonumber\\
&= \frac{81}{16}A_{x}^{2}A_{y}^{2} + O\big((A_{x}A_{y})^{3}\big).\label{eq:dxy_C2_C3}
\end{align}
Substituting~\eqref{eq:A2_phase_z3} and~\eqref{eq:B2_phase_z3} into $\frac{81}{16}A_{x}^{2}A_{y}^{2}$ gives
\begin{align}
\frac{81}{16}A_{x}^{2}A_{y}^{2}
&= \Delta x\,\Delta y + \frac{1}{3}\Delta x\,\Delta y\Big(\sqrt{\Delta x}\cos(3\theta_{x}) + \sqrt{\Delta y}\cos(3\theta_{y})\Big)\nonumber\\
&\quad + O\big(\Delta x^{2}\Delta y + \Delta x\,\Delta y^{2}\big).\label{eq:Ax2Ay2_expand}
\end{align}
Since $A_{x} = O(\sqrt{\Delta x})$ and $A_{y} = O(\sqrt{\Delta y})$, the remainder in~\eqref{eq:dxy_C2_C3} satisfies $(A_{x}A_{y})^{3} = O(\Delta x^{3/2}\Delta y^{3/2}) = o(\Delta x^{3/2}\Delta y + \Delta x\,\Delta y^{3/2})$ as $(\Delta x, \Delta y) \to (0^{+}, 0^{+})$, independently of the ratio $\Delta x / \Delta y$. Hence
\begin{align}
\Delta_{X+Y}
&= \Delta x\,\Delta y + \frac{1}{3}\Delta x\,\Delta y\Big(\sqrt{\Delta x}\cos(3\theta_{x}) + \sqrt{\Delta y}\cos(3\theta_{y})\Big)\nonumber\\
&\quad + o\big(\Delta x^{3/2}\Delta y + \Delta x\,\Delta y^{3/2}\big).\label{eq:dxy_final_asymp}
\end{align}
Since $\Delta x > 0$ and $\Delta y > 0$, maximizing $\Delta_{X+Y}$ for sufficiently small $\Delta x, \Delta y$ requires $\cos(3\theta_{x}) = 1$ and $\cos(3\theta_{y}) = 1$. Thus~\eqref{eq:phase_quant} holds.
\end{IEEEproof}

\subsection{Symmetry of Minimizers Near Uniformity}

\begin{proposition}[Symmetry of Minimizers Near Uniformity]\label{prop:sym_opt}
There exists $\varepsilon_{0} > 0$ such that for all $x, y \in (\ln 3 - \varepsilon_{0}, \ln 3)$, any pair of independent distributions $(P_{X}, P_{Y})$ achieving the minimum in~\eqref{eq:f3_def} satisfies, up to circular translations,
\begin{equation}
P_{X}(j) = P_{X}(-j \bmod 3) \quad \text{and} \quad P_{Y}(j) = P_{Y}(-j \bmod 3)\label{eq:PX_PY_even}
\end{equation}
for all $j \in \mathbb{Z}_{3}$. 
\end{proposition}

\begin{IEEEproof}
Let $(P_{X}, P_{Y})$ achieve the minimum in~\eqref{eq:f3_def} for $x, y \in (\ln 3 - \varepsilon_{0}, \ln 3)$. By Theorem~\ref{thm:phase}, $\theta_{x} = 2\pi c_{x}/3$ and $\theta_{y} = 2\pi c_{y}/3$ for some $c_{x}, c_{y} \in \{0, 1, 2\}$. Defining the shifted variables $\tilde{X} \triangleq  (X + c_{x}) \bmod 3$ and $\tilde{Y} \triangleq  (Y + c_{y}) \bmod 3$, translation invariance of Shannon entropy gives $H(\tilde{X}) = H(X) = x$, $H(\tilde{Y}) = H(Y) = y$, and $H(\tilde{X} + \tilde{Y}) = H(X + Y + c_{x} + c_{y}) = H(X + Y)$. Moreover, both shifted distributions have zero phase:
\begin{equation}
P_{\tilde{X}}(j) = \frac{1}{3} + A_{x}\cos\!\left(\frac{2\pi j}{3}\right), \qquad P_{\tilde{Y}}(j) = \frac{1}{3} + A_{y}\cos\!\left(\frac{2\pi j}{3}\right).\label{eq:canonical_waves}
\end{equation}
Since the cosine function is even and $2\pi$-periodic, we have $\cos\!\left(\frac{2\pi(-j)}{3}\right) = \cos\!\left(\frac{2\pi j}{3}\right)$ for every $j \in \mathbb{Z}_{3}$, which yields $P_{\tilde{X}}(j) = P_{\tilde{X}}(-j \bmod 3)$ and $P_{\tilde{Y}}(j) = P_{\tilde{Y}}(-j \bmod 3)$.
\end{IEEEproof}

\begin{figure}[h!]
\centering
\includegraphics[width=\linewidth]{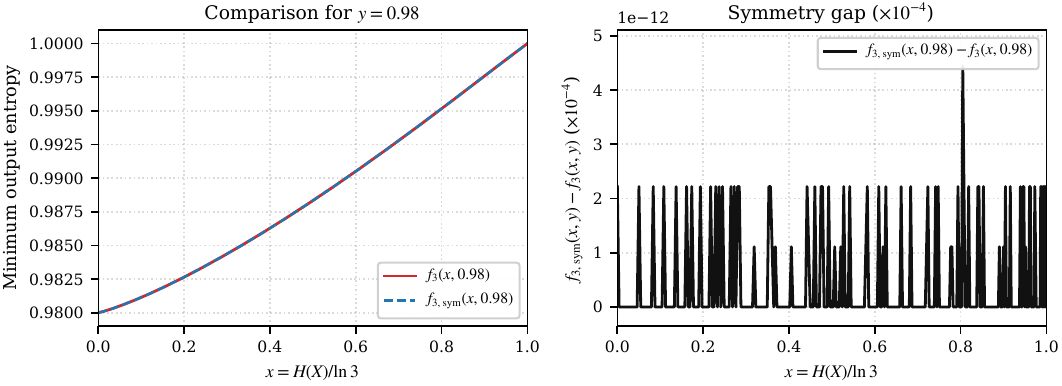}
\caption{Comparison between the unrestricted minimum output entropy $f_{3}(x, y)$ and its symmetric restriction $f_{3,\mathrm{sym}}(x, y)$ for fixed $y = 0.98$ (normalized by $\ln 3$): (a) direct comparison on $x \in (0, 1)$ (the two curves are undistinguishable at the level of the figure); (b) symmetry gap $f_{3,\mathrm{sym}}(x, y) - f_{3}(x, y)$, which vanishes near $x = 1$.}
\label{fig:f3_vs_f3sym_y098}
\end{figure}

Proposition~\ref{prop:sym_opt} states that in a neighborhood for the uniform distribution, up to cyclic permutation, the ternary probability distributions can be taken symmetric, of the form $(1 - 2p, p, p)$.
Let $\mathcal{P}_{\mathrm{sym}}(\mathbb{Z}_{3}) \triangleq  \big\{(1 - 2p, p, p) : p \in [0, 1/2]\big\}$ denote the set of symmetric distributions on $\mathbb{Z}_{3}$ (satisfying $P(1) = P(2)$), and define the symmetrically restricted minimum output entropy function
\begin{equation}
f_{3,\mathrm{sym}}(x, y) \triangleq  \min_{\substack{P_{X}, P_{Y} \in \mathcal{P}_{\mathrm{sym}}(\mathbb{Z}_{3}) \\ H(X) = x,\, H(Y) = y}} H(X + Y).\label{eq:f3_sym_def}
\end{equation}
Fig.~\ref{fig:f3_vs_f3sym_y098} compares $x \mapsto f_{3}(x, y)$ and $x \mapsto f_{3,\mathrm{sym}}(x, y)$ (with entropies normalized by $\ln 3$) for fixed $y = 0.98$. While asymmetric distributions achieve strictly lower output entropy at low marginal entropies ($f_{3}(x, 0.98) < f_{3,\mathrm{sym}}(x, 0.98)$), the two curves merge identically above a symmetry threshold $x_{c}(0.98) < 1$ near uniformity, confirming Proposition~\ref{prop:sym_opt}.

\section{Local Concavity Near Uniformity and Refutation on $\mathbb{Z}_{3}$}\label{sec:refutation_Z3}

By Proposition~\ref{prop:sym_opt}, for all $x, y \in (\ln 3 - \varepsilon_{0}, \ln 3)$, the minimum in~\eqref{eq:f3_def} is attained by distributions of the form $(1 - 2p, p, p)$ with $p \in (0, 1/3)$. Indeed, $A_{x} > 0$ in~\eqref{eq:canonical_waves} implies $P_{\tilde{X}}(0) > P_{\tilde{X}}(1) = P_{\tilde{X}}(2)$. We now parameterize these distributions in the DFT domain and apply the elasticity framework of Section~II to prove that $x \mapsto f_{3}(x, y)$ is strictly concave near $x = \ln 3$.

\subsection{DFT Parameterization and Exact Formula for $f_{3}$ Near Uniformity}

For any distribution $P = (1 - 2p, p, p)$ on $\mathbb{Z}_{3}$ with $p \in [0, 1/3]$, the first DFT coefficient is :
\begin{equation}
s \triangleq  \hat{P}(1) = 1 - 3p \in [0, 1],\label{eq:s_param_Z3}
\end{equation}
so that $p = (1 - s)/3$ and $1 - 2p = (1 + 2s)/3$. Writing $P_{s} \triangleq  \big(\frac{1 + 2s}{3}, \frac{1 - s}{3}, \frac{1 - s}{3}\big)$ for $s \in [0, 1]$, its Shannon entropy is
\begin{equation}
\varphi_{3}(s) \triangleq  H(P_{s}) = -\frac{1 + 2s}{3}\ln\!\left(\frac{1 + 2s}{3}\right) - 2\frac{1 - s}{3}\ln\!\left(\frac{1 - s}{3}\right),\label{eq:phi3_def}
\end{equation}
with $\varphi_{3}(0) = \ln 3$ and $\varphi_{3}(1) = 0$. Differentiating~\eqref{eq:phi3_def} twice on $(0, 1)$ gives the sensitivity $S_{3}(s) \triangleq  -\varphi_{3}'(s)$ and discrete Fisher information $I_{3}(s) \triangleq  -\varphi_{3}''(s) = S_{3}'(s)$:
\begin{equation}
S_{3}(s) = \frac{2}{3}\ln\!\left(\frac{1 + 2s}{1 - s}\right) > 0, \qquad I_{3}(s) = \frac{2}{(1 - s)(1 + 2s)} > 0.\label{eq:S3_I3}
\end{equation}
In particular, $\varphi_{3} : [0, 1] \to [0, \ln 3]$ is continuous and strictly decreasing, with inverse $\varphi_{3}^{-1} : [0, \ln 3] \to [0, 1]$.

\begin{proposition}[Local Representation of $f_{3}$]\label{prop:f3_local_phi3}
For all $x, y \in (\ln 3 - \varepsilon_{0}, \ln 3)$, where $\varepsilon_{0} > 0$ is given by Proposition~\ref{prop:sym_opt},
\begin{equation}
f_{3}(x, y) = \varphi_{3}\big(\varphi_{3}^{-1}(x)\varphi_{3}^{-1}(y)\big).\label{eq:f3_phi3_exact}
\end{equation}
\end{proposition}

\begin{IEEEproof}
Fix $x, y \in (\ln 3 - \varepsilon_{0}, \ln 3)$. By Proposition~\ref{prop:sym_opt}, the minimum in~\eqref{eq:f3_def} is attained by a pair $(\tilde{X}, \tilde{Y})$ with $P_{\tilde{X}} = P_{s}$ and $P_{\tilde{Y}} = P_{t}$ for some $s, t \in (0, 1)$. Since $\varphi_{3}(s) = H(\tilde{X}) = x$ and $\varphi_{3}(t) = H(\tilde{Y}) = y$, we have $s = \varphi_{3}^{-1}(x)$ and $t = \varphi_{3}^{-1}(y)$. By the DFT convolution theorem on $\mathbb{Z}_{3}$, $\widehat{(P_{s} * P_{t})}(1) = \hat{P}_{s}(1)\hat{P}_{t}(1) = st \in (0, 1)$, and since a distribution of the form $(1 - 2p, p, p)$ is uniquely determined by its first DFT coefficient, $P_{s} * P_{t} = P_{st}$. Therefore, $f_{3}(x, y) = H(P_{st}) = \varphi_{3}(st)$. Substituting $s = \varphi_{3}^{-1}(x)$ and $t = \varphi_{3}^{-1}(y)$ gives~\eqref{eq:f3_phi3_exact}.
\end{IEEEproof}

\subsection{Elasticity Near Uniformity and Refutation of the Conjecture}

From~\eqref{eq:S3_I3}, the elasticity of sensitivity on $\mathbb{Z}_{3}$ is defined for $s \in (0, 1)$ by
\begin{equation}
\mathcal{E}_{S_{3}}(s) \triangleq  \frac{s S_{3}'(s)}{S_{3}(s)} = \frac{s I_{3}(s)}{S_{3}(s)} = \frac{3s}{(1 - s)(1 + 2s)\ln\!\left(\frac{1 + 2s}{1 - s}\right)}.\label{eq:elas_Z3}
\end{equation}

\begin{lemma}[Strict Decrease of $\mathcal{E}_{S_{3}}$ Near $s = 0$]\label{lem:elas_Z3_asymp}
The elasticity $\mathcal{E}_{S_{3}}$ satisfies
\begin{equation}
\mathcal{E}_{S_{3}}'(s) = -\frac{1}{2} + O(s) \qquad \text{as } s \to 0^{+}.\label{eq:elas_Z3_deriv_asymp}
\end{equation}
Consequently, there exists $s_{0} \in (0, 1]$ such that $\mathcal{E}_{S_{3}}$ is strictly decreasing on $(0, s_{0})$.
\end{lemma}

\begin{IEEEproof}
Differentiating $\mathcal{E}_{S_{3}}(s) = s I_{3}(s)/S_{3}(s)$ on $(0, 1)$ using $S_{3}'(s) = I_{3}(s)$ yields
\begin{equation}
\mathcal{E}_{S_{3}}'(s) = \frac{\big(I_{3}(s) + s I_{3}'(s)\big)S_{3}(s) - s\big(I_{3}(s)\big)^{2}}{S_{3}(s)^{2}}.\label{eq:elas_Z3_quotient}
\end{equation}
From~\eqref{eq:S3_I3}, $I_{3}(s) = 2/(1 + s - 2s^{2})$ and $I_{3}'(s) = 2(4s - 1)/(1 + s - 2s^{2})^{2}$, which expand around $s = 0$ as
\begin{equation}
I_{3}(s) = 2 - 2s + O(s^{2}), \qquad I_{3}'(s) = -2 + O(s).\label{eq:I3_taylor}
\end{equation}
Integrating $S_{3}'(s) = I_{3}(s)$ with $S_{3}(0) = 0$ gives $S_{3}(s) = 2s - s^{2} + O(s^{3})$. Substituting these expansions into~\eqref{eq:elas_Z3_quotient} yields
\begin{align}
\mathcal{E}_{S_{3}}'(s)
&= \frac{\big(2 - 4s + O(s^{2})\big)\big(2s - s^{2} + O(s^{3})\big) - s\big(2 - 2s + O(s^{2})\big)^{2}}{\big(2s - s^{2} + O(s^{3})\big)^{2}}\nonumber\\
&= \frac{-2s^{2} + O(s^{3})}{4s^{2} + O(s^{3})} = -\frac{1}{2} + O(s).\label{eq:elas_Z3_deriv_proof}
\end{align}
Since $\lim_{s \to 0^{+}} \mathcal{E}_{S_{3}}'(s) = -1/2 < 0$, there exists $s_{0} \in (0, 1]$ such that $\mathcal{E}_{S_{3}}'(s) < 0$ on $(0, s_{0})$, so $\mathcal{E}_{S_{3}}$ is strictly decreasing on $(0, s_{0})$.
\end{IEEEproof}

\begin{figure}[h!]
\centering
\includegraphics[width=.7\linewidth]{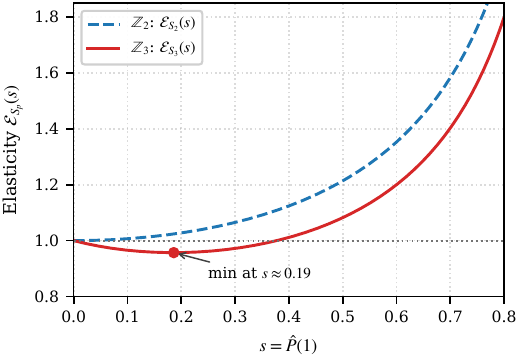}
\caption{Elasticity of the Sensitivity $\mathcal{E}_{S_{p}}(s)$ as a function of the parameter $s = \hat{P}(1)$ on $\mathbb{Z}_{2}$ and $\mathbb{Z}_{3}$. Unlike $\mathcal{E}_{S_{2}}$, which is strictly increasing on $(0, 1)$, $\mathcal{E}_{S_{3}}$ decreases near $s = 0$ with slope $\mathcal{E}_{S_{3}}'(0^{+}) = -1/2$, implying strict local concavity of $x \mapsto f_{3}(x, y)$ near $x = \ln 3$.}
\label{fig:elasticity_z2_z3}
\end{figure}

Fig.~\ref{fig:elasticity_z2_z3} illustrates the contrasting behavior of the elasticity of the sensitivity $\mathcal{E}_{S_{p}}(s)$ on $\mathbb{Z}_{2}$ and $\mathbb{Z}_{3}$, highlighting the initial decrease on $\mathbb{Z}_{3}$ that induces strict local concavity near the uniform.

\begin{theorem}[Refutation of the MGL Conjecture on $\mathbb{Z}_{3}$]\label{thm:refutation_Z3}
There exists $\eta_{0} > 0$ such that for every fixed $y \in (\ln 3 - \eta_{0}, \ln 3)$, the function $x \mapsto f_{3}(x, y)$ is strictly concave on $(\ln 3 - \eta_{0}, \ln 3)$. Consequently, Jog and Anantharam's conjecture fails for $G = \mathbb{Z}_{3}$.
\end{theorem}

\begin{IEEEproof}
Set $\eta_{0} \triangleq  \min\{\varepsilon_{0},\, \ln 3 - \varphi_{3}(s_{0})\} > 0$, fix $y \in (\ln 3 - \eta_{0}, \ln 3)$, and let $t \triangleq  \varphi_{3}^{-1}(y) \in (0, s_{0})$. By Proposition~\ref{prop:f3_local_phi3}, for every $x \in (\ln 3 - \eta_{0}, \ln 3)$ with $s \triangleq  \varphi_{3}^{-1}(x) \in (0, s_{0})$, we have $f_{3}(x, y) = \varphi_{3}\big(t\varphi_{3}^{-1}(x)\big)$. Applying~\eqref{eq:pivotal_first_deriv} and~\eqref{eq:pivotal_log_deriv} from the proof of Lemma~\ref{lem:pivotal} to $\varphi_{3}$ gives
\begin{equation}
\frac{\partial f_{3}}{\partial x}(x, y) = \frac{t\,S_{3}(ts)}{S_{3}(s)}, \quad \frac{d}{ds}\ln\!\left(\frac{t\,S_{3}(ts)}{S_{3}(s)}\right) = \frac{\mathcal{E}_{S_{3}}(ts) - \mathcal{E}_{S_{3}}(s)}{s}.\label{eq:df3_pivotal}
\end{equation}
Since $0 < ts < s < s_{0}$ and $\mathcal{E}_{S_{3}}$ is strictly decreasing on $(0, s_{0})$ by Lemma~\ref{lem:elas_Z3_asymp}, we have $\mathcal{E}_{S_{3}}(ts) > \mathcal{E}_{S_{3}}(s)$. Hence $s \mapsto t S_{3}(ts)/S_{3}(s)$ is strictly increasing on $(0, s_{0})$. Because $s = \varphi_{3}^{-1}(x)$ is strictly decreasing in $x$, $\partial f_{3}/\partial x(x, y)$ is strictly decreasing on $(\ln 3 - \eta_{0}, \ln 3)$. Hence $x \mapsto f_{3}(x, y)$ is strictly concave near $x = \ln 3$, which refutes the conjecture of~\cite{b2}.
\end{IEEEproof}

\subsection{Numerical Evidence of Our Theoretical Findings}

\begin{figure}[h!]
\centering
\includegraphics[width=\linewidth]{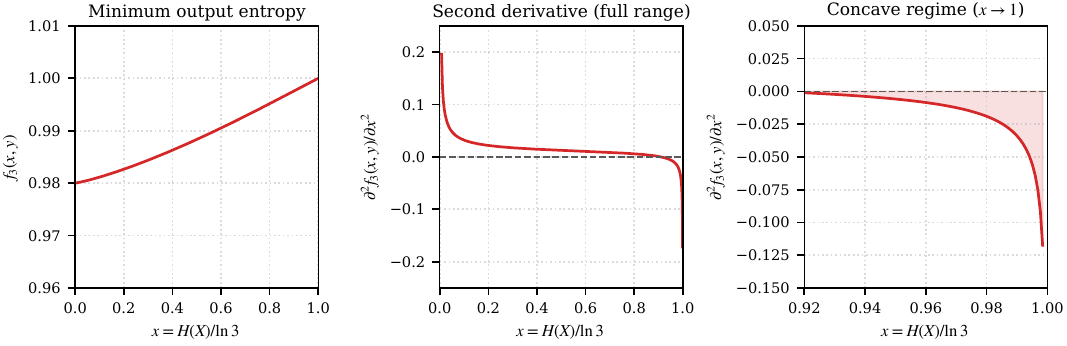}
\caption{Normalized minimum output entropy $x \mapsto f_{3}(x, y)$ over $(0, 1)$ and its second derivative $\partial^{2} f_{3}(x, y)/\partial x^{2}$ in the near-uniform concave regime for fixed $y = 0.98$.}
\label{fig:f3_second_deriv}
\end{figure}

Fig.~\ref{fig:f3_second_deriv} confirms the behavior of Theorem~\ref{thm:refutation_Z3} numerically: Near $x = \ln 3$, $f_{3}(x, y)$ satisfies $\partial^{2} f_{3}(x, y)/\partial x^{2} < 0$. To plot these curves, we sample distributions at fixed entropy using the $(s, \theta)$ parameterization $H(p_{0}, p_{1}, p_{2}) = h_{2}(s) + s\,h_{2}(\theta)$ (this decomposition comes from the grouping property of Shannon entropy, just like in Fano's inequality). Next, note that $H(aX + b + aY + c) = H(X + Y)$ for any invertible $a \in \mathbb{Z}_{3}^{\times}$ and any $b, c \in \mathbb{Z}_{3}$, since $z \mapsto az + b + c$ is a bijection on $\mathbb{Z}_{3}$. Let $P_{X} = (p_{0}, p_{1}, p_{2})$ and $P_{Y} = (q_{0}, q_{1}, q_{2})$. We may pick $a$ and $b$ so that $p_{0} \ge p_{1} \ge p_{2}$, and then pick $c$ so that $q_{0} \ge q_{1}, q_{2}$. Restricting to such ordered pairs shrinks the sampling domain considerably.

\section*{Acknowledgment}

The authors acknowledge discussions and contributions from Alex Martinez Rivera and Julien Béguinot during an earlier stage of this work (April-June 2025).







\end{document}